\documentclass[aps,reprint,superscriptaddress,longbibliography,floatfix]{revtex4-2}

\usepackage{amsmath,amssymb}
\usepackage{capt-of}
\usepackage{graphicx}
\usepackage{iftex}
\ifPDFTeX
\fi
\ifXeTeX
  \AtBeginDvi{}
\fi
\usepackage{xcolor}
\usepackage[hidelinks]{hyperref}

\newcommand{\paperheading}[2]{%
  \par\indent\pdfbookmark[1]{#2}{main.#1}%
  \emph{#2.}---\ignorespaces
}

\begin{document}

\title{Gain-competition enabled parallel all-optical gate array in a
polarization-programmable degenerate laser}

\author{Yunru Chen}
\affiliation{School of Optical and Electronic Information, Huazhong University of Science and Technology, Wuhan, China}
\author{Hengyang Li}
\email{hengyangli@sjtu.edu.cn}
\affiliation{School of Physics and Astronomy, Shanghai Jiao Tong University, Shanghai, China}
\author{Maolin Wang}
\affiliation{School of Optical and Electronic Information, Huazhong University of Science and Technology, Wuhan, China}
\author{Yu Xiao}
\email{xiaoyutm@hust.edu.cn}
\affiliation{School of Optical and Electronic Information, Huazhong University of Science and Technology, Wuhan, China}
\author{Xiahui Tang}
\affiliation{School of Optical and Electronic Information, Huazhong University of Science and Technology, Wuhan, China}
\author{Yingxiong Qin}
\affiliation{School of Optical and Electronic Information, Huazhong University of Science and Technology, Wuhan, China}
\author{Gang Xu}
\email{gang_xu@hust.edu.cn}
\affiliation{School of Optical and Electronic Information, Huazhong University of Science and Technology, Wuhan, China}

\begin{abstract}
Gain competition arising from shared population inversion offers a promising path for
all-optical control within laser resonators, yet practical implementation of spatially parallel
logic functionality has remained elusive. Here, we realize a parallel all-optical gate array
inside a polarization-programmable self-imaging degenerate Nd:YAG laser. With this
architecture, two spatial light modulators (SLMs) independently impose local cavity losses on
vertically polarized signal patterns and horizontally polarized control patterns. Where these
orthogonally polarized fields overlap in the gain medium, competition for population inversion
enables the control field to gate signal-light emission. From a theoretical point of view, a
two-reservoir model rationalizes partial gain sharing and reproduces our experimental
observation of co-lasing for two orthogonal polarization within a finite cavity-loss operating
window. In this regime, enhanced control-field strength progressively suppresses the signal,
whose lasing is fully quenched when its gain falls below the cavity-loss threshold. Therefore,
independent configuration of signal and control patterns produces reconfigurable binary Boolean
outputs following the signal-AND-NOT-control logic rule, together with multilevel intensity
tuning across the spatial array. Our results establish degenerate laser resonators as a
reconfigurable hardware platform for parallel processing of spatially encoded optical data.
\end{abstract}

\maketitle

\paperheading{introduction}{Introduction}
All-optical logic aims to manipulate one optical field by another via light-matter coupling,
leveraging the intrinsic speed and bandwidth of photons while bypassing the latency bottleneck
of optical-electronic conversion~\cite{Dai2026,Jiao2022,Bhatt2026}. Motivated by these
benefits, optical gating and transistor-like light-control responses have been demonstrated in
a variety of physical platforms, such as nonlinear liquid crystals~\cite{Wang2016},
exciton-polariton microcavities~\cite{Zasedatelev2019,Li2024,Sannikov2024}, injection-locked
lasers~\cite{Lerber2019}, and Kerr microresonators~\cite{Moroney2020}. Nevertheless, these
existing implementations face technical constraints, including high switching
powers~\cite{Wang2016}, resonant energy and momentum matching constraints~\cite{Sannikov2024},
and sensitivity to frequency detuning~\cite{Lerber2019}. Beyond these constraints, image
processing~\cite{Bhatt2026} and spatial-data computing~\cite{Dong2024,Damaceno2026} further
demand spatially parallel logic, in which numerous gates operate simultaneously across a
spatial pixel grid~\cite{Tanida1983}. Therefore, how to harness the intrinsic gain dynamics of
lasers to perform spatially parallel logic operations directly within the lasing process
remains an open question. In particular, free space implementations of such gate arrays face
persistent obstacles: reliable pixel wise programmability remains difficult, achievable array
sizes might be bounded~\cite{Damaceno2026} and cross-talked~\cite{Moreno2021,Liu2023}. These
constraints limit their practical deployment for scalable spatial information processing.

Against this backdrop, intracavity laser architectures provide an appealing alternative, where
optical gain can be exploited to mitigate power demands while integrating gating functionality
within lasing dynamics~\cite{Shi2024,Gallagher1990}. Cross-gain saturation can suppress
competing lasing modes~\cite{Ge2016,Zhang2019}, and the strength of this interaction depends on
mode overlap in the gain medium~\cite{Eliezer2022}. In this work, we employ a
polarization-programmable degenerate laser cavity with two independent spatial light modulators
(SLMs), which separately configure orthogonal-polarization signal and control patterns across
the transverse plane. The underlying physics is captured by a two-reservoir gain model:
orthogonally polarized fields access overlapping but distinguishable subsets of inverted gain
centers~\cite{McKay2007,Schwartz2009}, enabling partial gain sharing rather than exclusive mode
competition. The self-imaging property of degenerate resonators allows a large number of
transverse modes to lase simultaneously~\cite{Arnaud1969,Xu2024,Tradonsky2021,Forbes2019},
providing a basis for spatially addressable logic pixels. We experimentally demonstrate
gain-competition mediated Boolean gating across the spatial aperture of this cavity. Local
depletion of the shared gain reservoir by the control field suppresses signal emission at
overlapping pixels, yielding reconfigurable logic operations governed by the local
polarization-resolved gain balance. This framework enables pixel-level gating by independently
programming the local feedback of orthogonally polarized fields, thereby realizing spatially
parallel logic operations within a single laser resonator.

\begin{figure*}[tbp]
\centering
\includegraphics[width=\textwidth]{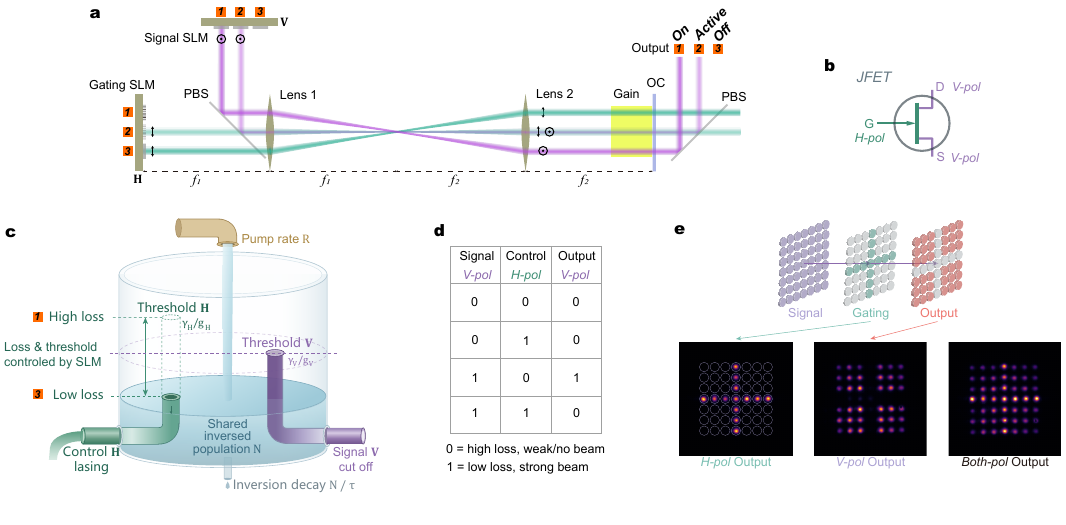}
\caption{(a) Self-imaging degenerate Nd:YAG cavity. Two SLMs independently set the local cavity losses
for the vertically polarized signal (\(V\)) and the horizontally polarized control (\(H\)). PBS
and OC denote the polarizing beam splitter and output coupler. Labels 1-3 indicate bright,
partially suppressed and off states. (b) Junction field-effect transistor (JFET) analogy, with
\(H\) acting as the gate and \(V\) as the controlled channel. (c) Conceptual diagram of the two
polarization components competing for shared gain. (d) Truth table for \(O = S \land
\overline{G}\), where \(S\) and \(G\) denote the signal and control inputs and \(O\) denotes
the \(V\) output. The symbols 1 and 0 denote low loss and high loss states, respectively. (e)
Top, signal pattern, cross-shaped control pattern and expected \(V\) output. Bottom, measured
\(H\), \(V\) and combined outputs.}
\label{fig:setup}
\end{figure*}

\paperheading{experimental-model}{Experimental setup and theoretical model}
Our experimental platform comprises a polarization-programmable self-imaging degenerate laser
cavity with a side-pumped Nd:YAG gain medium, as shown in Fig.~\ref{fig:setup}(a). A polarizing
beam splitter directs the vertically polarized signal (\(V\)) and horizontally polarized
control (\(H\)) fields to separate SLMs, enabling independent programming of their local
feedback losses and spatial patterns. The self-imaging configuration preserves the transverse
array structure~\cite{Tradonsky2019} and ensures spatial overlap between corresponding signal
and control sites in the gain medium, where local gain competition mediates optical gating. The
output transverse intensity distribution of the signal field is recorded to read out the
resulting Boolean logic states across the aperture.

Each SLM uses a checkerboard phase pattern to regulate the effective feedback reflectivity by
diffracting part of the reflected light into higher orders outside the cavity
aperture~\cite{Ngcobo2013,Davis2021}, thereby translating independent spatial addressing into
controllable local lasing conditions. For an ideal checkerboard with equal areas assigned to
two alternating phase values, an actual phase difference \(\Delta\varphi\) gives an effective
power reflectivity \(\mathcal{R}_{\text{eff}} =
\mathcal{R}_{0}\cos^{2}(\Delta\varphi/2)\)~\cite{Davis2021}. Here, \(\mathcal{R}_{0}\) is the
reference reflectivity at zero phase difference; the calibration relating the applied SLM
commands to cavity loss is provided in the \hyperlink{sm:start}{Supplemental Material} (SM). Within the ideal
phase-difference interval from zero to \ensuremath{\pi}, increasing the phase difference
reduces feedback and raises the lasing threshold. The signal SLM therefore selects the sites
that can lase, while the control SLM determines whether their emission is retained, partially
suppressed or switched off.

While independent feedback controls the lasing conditions, the signal output also depends on
gain competition~\cite{Lamb1964,Cabrera2006}. A homogeneous single-reservoir model cannot
explain the observed polarization coexistence over a finite range of cavity
losses~\cite{Svelto2010}. We therefore introduce two effective inversion reservoirs to capture
both coexistence and competition. The first couples more strongly to the control field and the
second to the signal field, but both fields deplete both reservoirs. Applying the standard
laser rate equations~\cite{Svelto2010} to these two equally pumped reservoirs gives

\begin{equation}
\label{eq:rate-equations}
\begin{aligned}
\dot{n}_p &= \Bigl(\sum_{j=1}^{2} g_{p,j}N_j-\gamma_p\Bigr)n_p,\\
\dot{N}_j &= \frac{R}{2}-\frac{N_j}{\tau}
             -N_j\sum_{p=H,V} g_{p,j}n_p.
\end{aligned}
\end{equation}

\begin{figure*}[tbp]
\centering
\includegraphics[width=\textwidth]{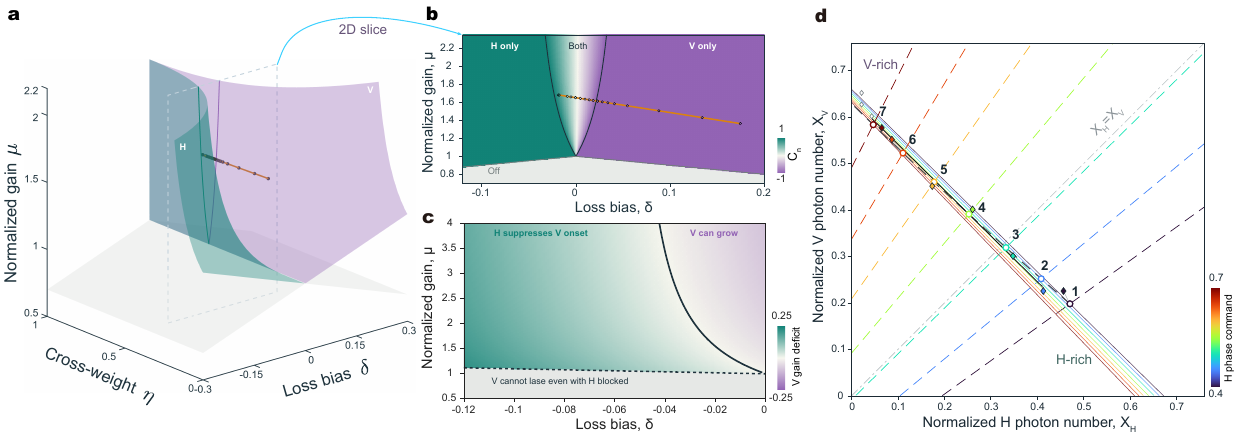}
\caption{(a) The coexistence region lies between the two boundary surfaces in the space of normalized
gain \(\mu\), loss bias \(\delta\) and coupling weight ratio \(\eta\). (b) Section at
\(\eta\approx0.618\). Color denotes the intracavity photon-number contrast \(C_n\). Green and
purple indicate a larger photon number for \(H\) and \(V\), respectively. Gray indicates that
neither polarization lases. The orange line traces the \(H\) scan at fixed pump and \(V\)
feedback. (c) When \(H\) lases alone, a weak \(V\) signal decays in the green region and grows
in the purple region. The solid black curve marks zero net gain for \(V\). The dashed curve
marks the \(V\) lasing threshold with \(H\) blocked. (d) Points 1-7 correspond to
\(\phi_H/\pi\) from 0.40 to 0.70 in steps of 0.05. For each setting, the solid line represents
the steady-state inversion balance in Eq.~\eqref{eq:steady-state}, and the dashed line of the
same color represents gain-loss balance for each polarization. Open circles mark the steady
states of the fitted model. Diamonds show the measured \(H\) and \(V\) powers used in the fit,
converted to normalized intracavity photon numbers using a fixed output scale factor for each
channel.}
\label{fig:model}
\end{figure*}

In these coupled equations, \(p = H,V\) labels the polarization and \(j = 1,2\) labels the
reservoir. The variables \(n_{p}\) and \(N_{j}\) denote the modal photon number and reservoir
inversion, respectively. The effective stimulated-emission coupling coefficient \(g_{p,j}\)
includes both material coupling~\cite{Brunel1997,De2013} and spatial
overlap~\cite{Eliezer2022}, and \(\gamma_{p}\) is the photon loss rate. The parameters \(R\)
and \(\tau\) are the total pump replenishment rate and inversion lifetime, respectively. The
term \(g_{p,j}N_{j}\) is the reservoir contribution to the modal gain rate. The corresponding
term \(g_{p,j}N_{j}n_{p}\) accounts for both stimulated photon generation and inversion
depletion, coupling the two fields through their shared inversion. We use an exchange-symmetric
coupling matrix

\begin{equation}
\label{eq:coupling-matrix}
\begin{pmatrix}
g_{H,1} & g_{H,2}\\
g_{V,1} & g_{V,2}
\end{pmatrix}
= \frac{2g}{1+\eta}
\begin{pmatrix}
1 & \eta\\
\eta & 1
\end{pmatrix},
\end{equation}

where \(g\) is the mean coupling coefficient and \(\eta\) is the ratio of weak to strong
coupling. This normalization gives both polarization components the same unsaturated gain,
\(gR\tau\). For \(0 < \eta < 1\), each polarization retains access to inversion that is not
fully depleted by the other, allowing coexistence over a finite range of losses. The reduction
from spatially nonuniform inversion to this symmetric two-reservoir model, together with the
output analysis, is detailed in the SM.

The reservoir picture in Fig.~\ref{fig:setup}(c) illustrates how pumping replenishes the
population inversion and thereby sustains stimulated emission into both fields. When the signal
reaches its lasing threshold while the control loss is kept high, it lases on its own. Reducing
the control loss allows the control field to build up and deplete the inversion more strongly.
At an appropriate operating point, the signal gain falls below its cavity loss and the signal
switches off. This regulation of the signal by the control channel is the basis of the JFET
analogy in Fig.~\ref{fig:setup}(b). Encoding high and low losses as inputs 0 and 1,
respectively, and selecting fully retained and suppressed signal states yields \(O = S \land
\overline{G}\), as illustrated in Fig.~\ref{fig:setup}(d). Fig.~\ref{fig:setup}(e) shows the
corresponding spatial readout. In this case, \(V\) emission weakens where the cross-shaped
\(H\) pattern overlaps the signal, while the other \(V\) sites remain bright. The
combined-polarization image retains the original array.

To map the range of losses over which both polarization states can lase, we introduce the mean
loss \(\overline{\gamma} = (\gamma_{H} + \gamma_{V})/2\), the normalized photon number \(x_{p}
= g\tau n_{p}\), and the dimensionless quantities

\begin{equation}
\label{eq:dimensionless-variables}
\mu=\frac{gR\tau}{\overline{\gamma}},\quad
\delta=\frac{\gamma_H-\gamma_V}{\gamma_H+\gamma_V},\quad
C_n=\frac{x_H-x_V}{x_H+x_V}.
\end{equation}

In these equations, the parameters \(\mu\) and \(\delta\) describe the unsaturated gain
relative to loss and the loss bias between the two polarization states, respectively. The
quantity \(C_{n}\) is the intracavity photon-number contrast. Each surface in
Fig.~\ref{fig:model}(a) marks the vanishing of one polarization component, with coexistence
between the two surfaces. As \(\eta\) approaches unity, the model approaches the
single-reservoir limit of complete gain sharing, strengthening competition and narrowing the
coexistence region.

\begin{figure*}[tbp]
\centering
\includegraphics[width=\textwidth]{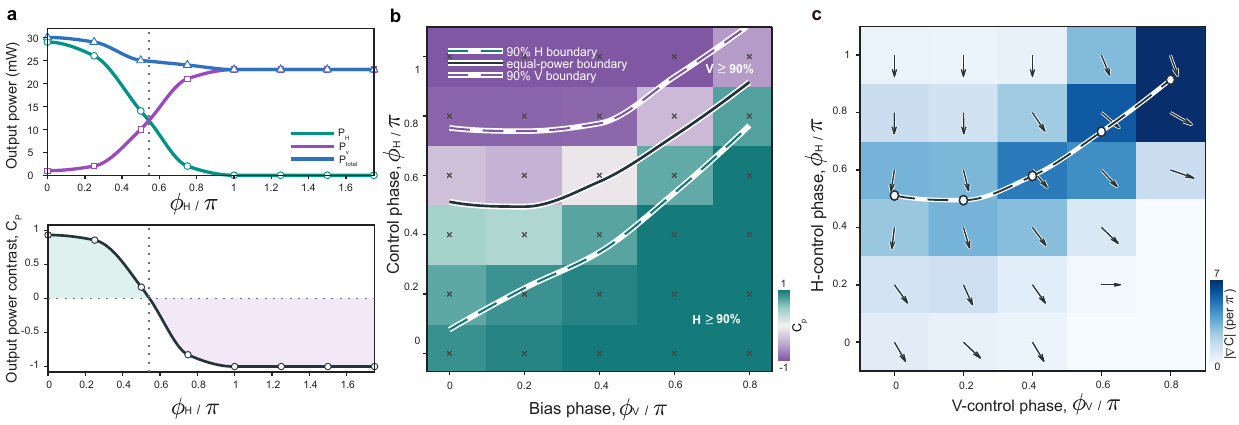}
\caption{(a) The pump current is 20 A and \(V\) feedback is fixed. The upper panel shows the \(H\) and
\(V\) output powers and the independently measured total output power as functions of the \(H\)
phase command. The lower panel shows the output power contrast \(C_P\) over the same \(H\)
phase scan. (b) The solid black line marks equal \(H\) control and \(V\) signal powers
(\(C_P=0\)). \(H\) dominates below the line and \(V\) above it. As the \(V\) phase command
increases, a higher \(H\) phase command is generally needed to bring the two output powers into
balance. \(H\) accounts for 90\% of the combined \(H\) and \(V\) power along the lower dashed
line, and \(V\) accounts for 90\% along the upper dashed line. Crosses mark the measured
settings. (c) Finite-difference gradient of \(C_P\) on the same grid. Color denotes the
gradient magnitude, and arrows point in the direction of increasing \(C_P\). The white circles
and curve mark the interpolated equal-power settings.}
\label{fig:contrast}
\end{figure*}

At fixed pump and signal losses, varying the control loss changes both the mean loss and the
loss difference, so \(\mu\) and \(\delta\) vary together. Fig.~\ref{fig:model}(b) is a section
through Fig.~\ref{fig:model}(a) at \(\eta \approx 0.618\). We obtain this effective coupling
ratio by fitting the measured \(H\) and \(V\) powers using the phase-to-loss calibration. The
intracavity photon-number contrast \(C_{n}\) distinguishes \(H\)-dominated (green) and
\(V\)-dominated (purple) regimes. Coexistence lies between the two black curves, with lighter
shades indicating nearly equal photon numbers. For the experimental parameters, \(\mu \approx
1.651(1 - \delta)\) (SM, Eq.~\eqref{sm:eq:15}), defining the orange scan trajectory in
Figs.~\ref{fig:model}(a) and \ref{fig:model}(b). Increasing the control loss moves the
operating point toward the signal-dominated region and progressively restores the signal.
Decreasing the control loss strengthens suppression.

To distinguish control-induced switching from the intrinsic absence of signal lasing,
Fig.~\ref{fig:model}(c) examines the small-signal net gain of \(V\) in the \(H\)-only steady
state and compares it with the \(V\) lasing threshold in the absence of \(H\). Denote the
steady-state inversion in reservoir \(j\) under \(H\)-only lasing by \(N_{j}^{(H)}\). The green
region satisfies \(\sum_j g_{V,j}N_j^{(H)} - \gamma_{V} < 0\). According to
Eq.~\eqref{eq:rate-equations}, this gain-loss difference determines the relative growth rate of
a weak \(V\) field, which therefore decays in this region. In the purple region, gain exceeds
loss and the \(V\) field can grow. In the gray region, \(V\) cannot lase even when \(H\) is
switched off. The green region above it therefore identifies control-induced switching: \(V\)
could otherwise lase, but competition from \(H\) suppresses its emission.

With the purpose of quantifying this continuous response within the coexistence region, we
examine the steady-state balance governing the photon numbers of both polarization components.
Pump replenishment balances inversion decay and photon loss from both polarization states,
while each field's gain equals its own cavity loss. These conditions give

\begin{equation}
\label{eq:steady-state}
\begin{gathered}
(1+\delta)x_H+(1-\delta)x_V = \mu-1,\\
x_H-x_V =
-\Bigl(\frac{1+\eta}{1-\eta}\Bigr)^2
\delta(1+x_H+x_V).
\end{gathered}
\end{equation}

To further visualize the photon-number response to control loss, Fig.~\ref{fig:model}(d)
represents the two balance conditions in Eq.~\eqref{eq:steady-state} as intersecting solid and
dashed lines, respectively. The intersection of lines of the same color determines the photon
numbers for a given setting. As the control loss increases, intersections 1-7 move from the
lower right to the upper left, indicating weaker \(H\) emission and stronger \(V\) emission.
The detailed derivation of the steady-state solutions, together with the experimental
phase-to-loss and output-power calibrations, is provided in the SM.

\begin{figure*}[tbp]
\centering
\includegraphics[width=0.70\textwidth]{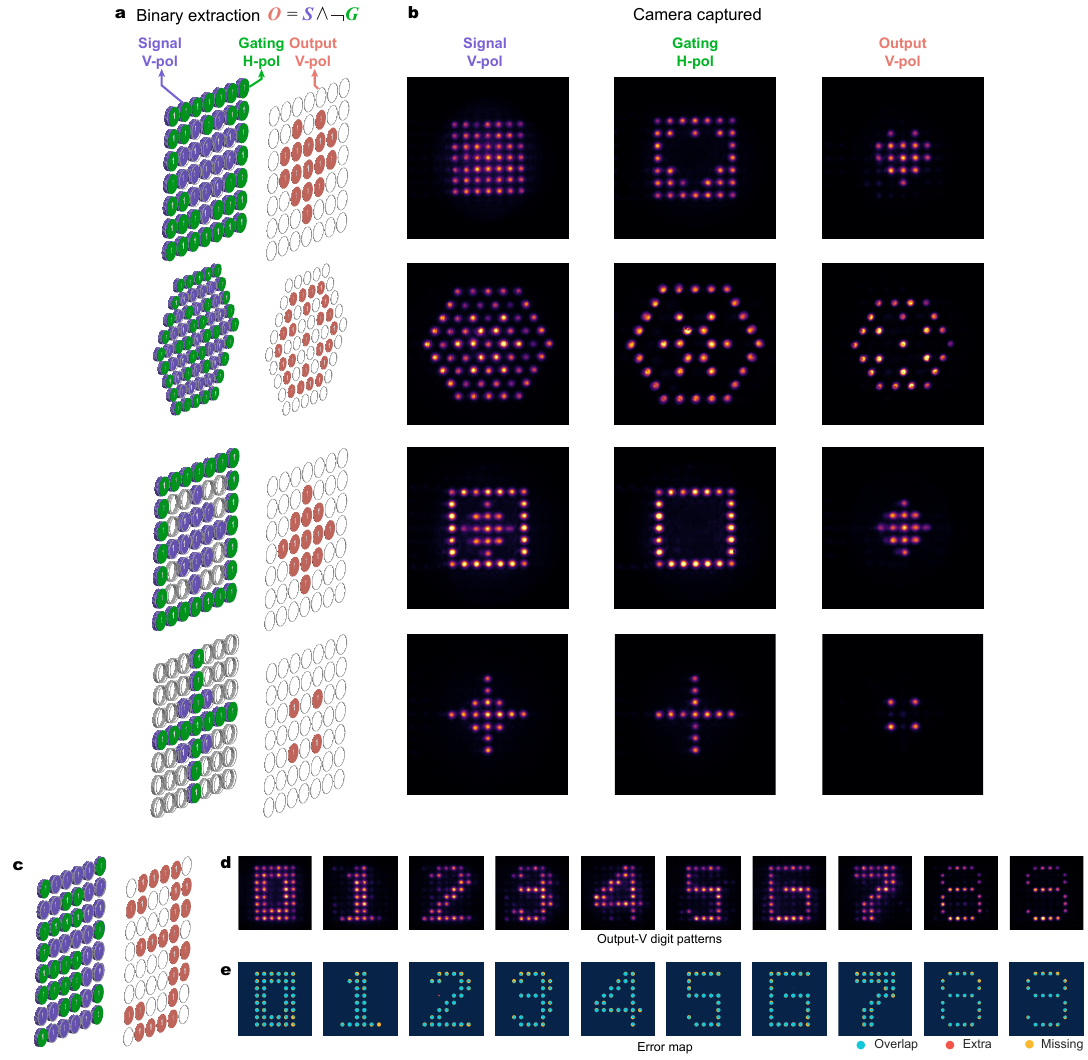}
\caption{(a) Four configurations of the signal input \(S\), control input \(G\) and expected \(V\)
output \(O\), with \(O = S \land \overline{G}\) at each site. In each pattern, 1 and 0 denote
the bright and dark states of the corresponding channel. (b) Camera images of the \(V\) signal
(left), \(H\) gating pattern (center) and gated \(V\) output (right). The four rows show a
fully enabled \(7\times 7\) square array, a hexagonal array and two further input mask
configurations. (c) Complementary control pattern for the digit 3, with \(H\) enabled outside
the target strokes. (d) \(V\) outputs for digits 0-9 obtained by changing the control mask at
fixed signal settings. (e) Corresponding error maps. Cyan marks overlap with the target, red
marks extra emission and yellow marks missing emission.}
\label{fig:arrays}
\end{figure*}

\paperheading{results}{Results and discussion}
To test whether the control field suppresses signal emission at fixed signal feedback, we
scanned the \(H\) SLM phase command at a pump current of 20 A with the \(V\) feedback fixed
(Fig.~\ref{fig:contrast}(a)). As \(\phi_H/\pi\) increased from 0 to 1.75, the measured \(H\)
power fell from 29 to 0 mW and the \(V\) power rose from 1 to 23 mW. The feedback calibration
indicates an overall increase in effective \(H\) cavity loss with the phase command. The
decrease in \(H\) power and recovery of \(V\) power follow the trend in
Fig.~\ref{fig:model}(b). The independently measured total output power fell from 30 to 23 mW.
The first relation in Eq.~\eqref{eq:steady-state} constrains the loss-weighted intracavity
photon numbers during coexistence, so changes in \(H\) loss can change total output power at
fixed pump current.

To further determine how this gating response depends on the feedback conditions of both
polarizations, we characterize their relative output contributions using the power contrast
\(C_P=(P_H-P_V)/(P_H+P_V)\)~\cite{Chekhova2021}, where \(P_H\) and \(P_V\) are the measured
output powers. The two output scale factors relate this quantity to the intracavity
photon-number contrast \(C_n\) through Eq.~\eqref{sm:eq:16} of the SM. In the lower panel of
Fig.~\ref{fig:contrast}(a), \(C_P\) changes sign as the dominant output shifts from \(H\) to
\(V\). The \(6\times 5\) feedback grid in Fig.~\ref{fig:contrast}(b) shows how the control
setting depends on the signal setting. \(C_P=0\) corresponds to equal powers, and \(C_P=+0.8\)
and \ensuremath{-}0.8 correspond to \(H\) and \(V\) contributing 90\% of the total,
respectively. As \(\phi_V\) increases, the equal-power value of \(\phi_H\) generally increases,
spanning \(0.495\pi\) to \(0.914\pi\). These contours mark fixed output power fractions. The
boundaries in Fig.~\ref{fig:model} mark lasing thresholds in the model.

Although the contrast map identifies the feedback conditions associated with different output
states, it does not directly reveal how sensitively these states respond to changes in either
feedback channel. To quantify this sensitivity, Fig.~\ref{fig:contrast}(c) evaluates the
finite-difference gradient of \(C_P\) over the same feedback grid~\cite{Fornberg1988}. The
gradient magnitude reflects the local sensitivity of the power contrast to feedback variations,
while its direction identifies the steepest increase in the H power fraction. On this \(6\times
5\) grid, the median absolute derivative of \(C_P\) with respect to \(\phi_H/\pi\) is
approximately 2.94 times that with respect to \(\phi_V/\pi\).

\begin{figure}[!t]
\centering
\includegraphics[width=0.91\columnwidth]{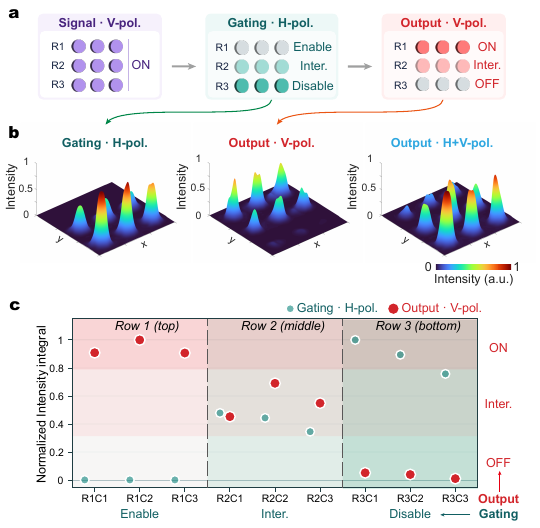}
\caption{(a) With all \(V\) inputs enabled, \(H\) feedback gives retained, partially suppressed and
strongly suppressed \(V\) output by row. (b) Normalized intensity surfaces for \(H\), \(V\) and
both polarization components (left to right). They show peaks in the middle row, and the
combined output retains all nine sites. (c) Net integrals of \(H\) (teal) and \(V\) (red) at
nine sites, each channel normalized to its own maximum. Intensity is integrated within a
40-pixel-radius circle after subtracting the median background from an annulus of inner and
outer radii 50 and 58 pixels. \(V\) row means are 0.9386, 0.5640 and 0.0336 (three sites per
row).}
\label{fig:multilevel}
\end{figure}

Having established the feedback conditions for controllable signal suppression, we next
investigate whether the same gating mechanism can be implemented simultaneously at multiple
spatial sites. The self-imaging cavity preserves the spatial correspondence between the
independently programmed signal and control arrays, enabling the local gating interaction to be
extended to parallel array operation. Fig.~\ref{fig:arrays}(a) encodes \(S\) and \(G\) as
binary inputs: 1 denotes a low-loss on setting and 0 a high-loss off setting. The expected
output \(O = S \land \overline{G}\) retains sites where the signal is on and control is off.
The left, center and right columns of Fig.~\ref{fig:arrays}(b) show the \(V\) signal, \(H\)
gating pattern and gated \(V\) output, respectively. Configuration 1 retains a heart-shaped
cluster from a fully enabled \(7\times 7\) square array; configuration 2 shows selective
suppression in a hexagonal honeycomb array. Configurations 3 and 4 vary both inputs, retaining
an internal cluster and isolated sites. All configurations demonstrate joint signal-control
selection at multiple sites in one degenerate cavity. The SM, Section~\ref{sm:sec:5}, reports the stability
of the output pattern and power.

Next, to demonstrate reconfigurability at fixed signal feedback, we fully enable the signal
array and program the control array to suppress emission outside the target pattern.
Fig.~\ref{fig:arrays}(c) illustrates this complementary gating strategy for the digit 3.
Changing only the complementary control pattern produces the digits 0-9 in
Fig.~\ref{fig:arrays}(d). In Fig.~\ref{fig:arrays}(e), the overlapping regions trace the main
outlines of the digits. Missing regions occur mainly at spot edges, and extra emission appears
in a few areas. Together with the different layouts in Fig.~\ref{fig:arrays}(b), these results
demonstrate reconfigurability in both spatial inputs and target patterns.

Partial gain sharing enables intermediate signal intensities within the coexistence region,
extending binary gating to multilevel intensity control. In Fig.~\ref{fig:multilevel}(a), all
sites of a \(3\times 3\) signal array are enabled, and three \(H\) feedback settings are
assigned by row. Fig.~\ref{fig:multilevel}(b) shows strong \(V\) and weak \(H\) peaks in the
first row, discernible peaks from both polarization components in the second, and strong \(H\)
peaks with markedly reduced \(V\) emission in the third. The combined-polarization image
retains all nine sites, with \(H\) emission at sites where \(V\) is suppressed.
Fig.~\ref{fig:multilevel}(c) subtracts the local background and normalizes the \(V\) integrals
to the maximum net \(V\) integral. The three rows contain three distinct sites each and have
mean values of approximately 0.94, 0.56 and 0.034, corresponding to bright, partially
suppressed and strongly suppressed signal output in this configuration. \(H\) and \(V\)
integrals use separate normalization factors. The spatial coexistence of \(H\) and \(V\)
emission at the same sites in the middle row is consistent with partial signal suppression in
the two-reservoir model. Spatial selection in Fig.~\ref{fig:arrays} and intensity control in
Fig.~\ref{fig:multilevel} thus sample different operating regimes of the same gain competition.

\paperheading{conclusion}{Conclusion}
In summary, we have realized spatially parallel all-optical gating within a
polarization-programmable degenerate laser by exploiting local gain competition between the two
orthogonally polarized field components. The two-reservoir model reveals that partial gain
sharing enables a controllable transition from polarization coexistence to competitive
exclusion, providing a unified physical mechanism for binary logic and multilevel intensity
control. By making this intrinsic mode-selection mechanism spatially programmable, our approach
integrates optical information processing directly into laser generation.

For broader perspectives, intracavity coupling combined with logic-level regeneration could
enable multistage cascading for more complex parallel all-optical logic operations. Introducing
temporal modulation could further extend this spatial gating mechanism to spatiotemporal
information processing.

\paperheading{acknowledgement}{Acknowledgement}
This work was supported by the National Natural Science Foundation of China (Grant Nos.
62675113 and 62275097).

G.~X is grateful to A.~Mussot and B.~Kibler for their warm hospitality and stimulating
discussions during his stay as a CNRS Visiting Professor in Lille and Dijon in
November 2025 and November 2026.

\bibliography{references}

\clearpage
\onecolumngrid
\renewcommand{\thepage}{S\arabic{page}}
\setcounter{page}{1}
\begingroup
\raggedbottom
\setlength{\abovedisplayskip}{5pt plus 2pt minus 1pt}
\setlength{\belowdisplayskip}{5pt plus 2pt minus 1pt}
\setlength{\abovedisplayshortskip}{3pt plus 1pt}
\setlength{\belowdisplayshortskip}{4pt plus 1pt}

\setcounter{section}{0}
\setcounter{subsection}{0}
\setcounter{figure}{0}
\setcounter{equation}{0}
\renewcommand{\thesection}{S\arabic{section}}
\renewcommand{\thesubsection}{\thesection.\arabic{subsection}}
\renewcommand{\thefigure}{S\arabic{figure}}
\renewcommand{\theequation}{S\arabic{equation}}
\renewcommand{\theHsection}{supp.\arabic{section}}
\renewcommand{\theHsubsection}{supp.\arabic{section}.\arabic{subsection}}
\renewcommand{\theHfigure}{supp.\arabic{figure}}
\renewcommand{\theHequation}{supp.\arabic{equation}}


\makeatletter
\renewcommand{\p@subsection}{}
\definecolor{suppcontentsblue}{RGB}{30,74,115}
\newcommand{\suppsection}[2]{%
  \section{#2}\label{#1}%
  \addcontentsline{stoc}{smsection}{\protect\numberline{\thesection}#2}%
}
\newcommand{\suppsubsection}[2]{%
  \subsection{#2}\label{#1}%
  \addcontentsline{stoc}{smsubsection}{\protect\numberline{\thesubsection}#2}%
}
\newcommand{\sm@contentsentry}[3]{%
  \noindent\hspace*{#1}\textcolor{suppcontentsblue}{#2}\hfill\mbox{#3}\par
}
\newcommand{\l@smsection}[2]{%
  \addvspace{0.55\baselineskip}\sm@contentsentry{0pt}{#1}{#2}%
}
\newcommand{\l@smsubsection}[2]{\sm@contentsentry{1.85em}{#1}{#2}}
\newcommand{\l@smreference}[2]{%
  \addvspace{0.65\baselineskip}\sm@contentsentry{1.85em}{#1}{#2}%
}
\def\toclevel@smsection{1}
\def\toclevel@smsubsection{2}
\def\toclevel@smreference{1}
\newcommand{\supplementcontents}{%
  \begin{center}\bfseries CONTENTS\end{center}%
  \begingroup
    \setlength{\parskip}{0pt}%
    \def\numberline##1{##1.\enspace}%
    \@starttoc{stoc}%
  \endgroup
  \par\addvspace{\baselineskip}%
}
\makeatother

\pdfbookmark[0]{Supplemental Material}{supplemental}
\begin{center}
  {\Large\bfseries \hypertarget{sm:start}{Supplemental Material}\par}
  \vspace{0.6em}
  {\large Gain-competition enabled parallel all-optical gate array in a
  polarization-programmable degenerate laser\par}
\end{center}

\supplementcontents

This document provides Supplemental Material for ``Gain-competition enabled parallel all-optical
gate array in a polarization-programmable degenerate laser.'' Section~\ref{sm:sec:1} describes
the experimental setup and the two polarization-resolved feedback arms. Section~\ref{sm:sec:2}
presents the reduction and steady-state analysis of the two-reservoir model, feedback
calibration, parameter fitting, calculation of power metrics, and spatial simulations.
Section~\ref{sm:sec:3} examines pattern control for a continuous beam. Section~\ref{sm:sec:4}
presents \emph{V}-channel output patterns at different pump currents. Section~\ref{sm:sec:5}
reports the temporal stability of the output pattern and power. Section~\ref{sm:sec:6} examines
the response to relative displacements between the signal and control patterns.
Section~\ref{sm:sec:7} presents far-field intensity distributions for different gating
configurations. \emph{H} and \emph{V} denote the control and signal polarizations, respectively.

\suppsection{sm:sec:1}{Experimental setup and polarization-resolved feedback arms}

The experiment uses the 1064 nm self-imaging degenerate Nd:YAG cavity shown in
Fig.~\ref{sm:fig:1}, which relays the transverse field between conjugate
planes~[\hyperref[sm:bib:1]{1}]. The gain crystal is 67 mm long, and the measured one-way
geometric cavity length is 1.380 m. The imaging lenses have focal lengths of 500 and 200 mm; the
output-coupler transmittance is 14.3\%.

\par\addvspace{0.45em}
\noindent\begin{minipage}{\linewidth}
\centering
\includegraphics[width=5.76in,height=0.68\textheight,keepaspectratio]{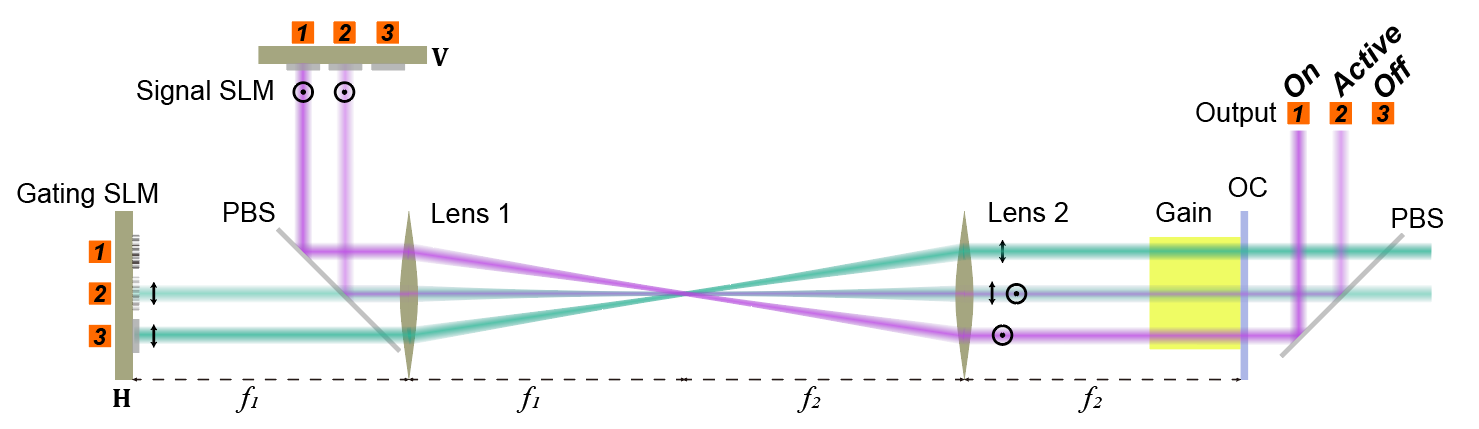}
\captionof{figure}{Feedback paths of the polarization-resolved degenerate laser cavity. The \emph{H} control arm
and \emph{V} signal arm each contain an SLM and share the Nd:YAG gain medium. Lens 1 and Lens 2
are the intracavity imaging lenses, with focal lengths \(f_{1}\) and \(f_{2}\), respectively.
PBS, polarizing beam splitter; OC, output coupler.}
\label{sm:fig:1}
\end{minipage}\par\addvspace{0.45em}

A polarizing beam splitter (PBS) separates the horizontal (\emph{H}) control and vertical
(\emph{V}) signal into two feedback arms that share the gain medium. Each arm contains a
phase-only spatial light modulator (SLM; Hamamatsu LCOS X15213-03; \(1272\times 1024\) pixels;
12.5~\(\mu\mathrm{m}\) pixel pitch) for independent programming of emission sites and feedback
strength. The checkerboard phase depth redistributes power among diffraction orders to tune the
zeroth-order feedback~[\hyperref[sm:bib:2]{2}]; the loss calibration is given in
Section~\ref{sm:sec:2.4}. Here, phase depth denotes a feedback modulation setting, rather than
the relative optical phase between the \emph{H} and \emph{V} outputs.

\suppsection{sm:sec:2}{Theoretical model}

\suppsubsection{sm:sec:2.1}{Model reduction and normalization}

Spatial structure and nonlinear modal interactions jointly shape the behavior of multimode
lasers~[\hyperref[sm:bib:3]{3}]. Let \(n_{p}\) denote the intracavity photon number for
polarization \(p\). Divide the gain region of a gate unit into volume elements \(m\), with local
inversion \(N_{m}\) and pump rate \(R_{m}\). The coefficient \(g_{p,m}\) includes material
coupling and mode overlap. For fixed mode profiles and negligible particle exchange between
elements,

\begin{subequations}\label{sm:eq:1}
\begin{align}
\frac{dn_{p}}{dt} &= n_{p}(\sum_{m}{g_{p,m}N_{m}} - \gamma_{p})\label{sm:eq:1a}\\
\frac{dN_{m}}{dt} &= R_{m} - \frac{N_{m}}{\tau} - N_{m}\sum_{p = H,V}{g_{p,m}n_{p}}\label{sm:eq:1b}
\end{align}
\end{subequations}

The elements are grouped into two effective inversion reservoirs: the first couples more
strongly to \emph{H}, and the second to \emph{V}. Define \(N_{j} = \sum_{m\in j}N_{m}\) and
\(R_{j} = \sum_{m\in j}R_{m}\). Approximating each group by a representative coupling
\(g_{p,j}\) and summing gives Eq.~\eqref{eq:rate-equations} of the main text, with the same
stimulated-emission coefficient in photon generation and inversion depletion. Representative
couplings, equal pumping, and exchange symmetry are closure assumptions; they do not identify
two microscopic ion populations.

Assign both reservoirs a pump rate \(R/2\) and lifetime \(\tau\), and write \(g_{p,j} =
gW_{p,j}\):

\begin{equation}\label{sm:eq:2}
W=\frac{2}{1+\eta}
\begin{pmatrix}
1 & \eta\\
\eta & 1
\end{pmatrix},
\qquad 0\leq\eta\leq 1
\end{equation}

The rows of \(W\) correspond to \emph{H} and \emph{V}, and the columns to the two inversion
reservoirs. Each row sums to 2, giving an unsaturated gain rate \(gR\tau\) for both
polarizations. The parameter \(\eta\) is the weak-to-strong coupling ratio. Define \(x_{p} =
g\tau n_{p}\), \(u_{j} = 2N_{j}/(R\tau)\), \(G_{P} = gR\tau t_{RT}\), and \(\alpha_{p} =
\gamma_{p}t_{RT}\), where \(t_{RT}\) is the common round-trip time. The steady-state inversion
and net gain per round trip are

\begin{equation}\label{sm:eq:3}
u_{j} = \frac{1}{1 + \sum_{p = H,V}{W_{p,j}x_{p}}},\qquad F_{p} = \frac{G_{P}}{2}\sum_{j = 1}^{2}{W_{p,j}u_{j}} - \alpha_{p}
\end{equation}

Here, \(\alpha_{p}\) is the logarithmic round-trip power loss, and \(F_{p}/t_{RT}\) is the net
growth rate per second. The common time scale cancels from \(\mu\) and \(\delta\) below, giving
the same coordinates as those defined using \(\gamma_{p}\) in the main text.

\suppsubsection{sm:sec:2.2}{Steady-state branches, coexistence boundaries, and switch-off}

Nonnegative steady states are selected by

\begin{equation}\label{sm:eq:4}
x_{p} \geq 0,\qquad F_{p} \leq 0,\qquad x_{p}F_{p} = 0
\end{equation}

For \emph{H}-only operation, set \(x_{V} = 0\), solve \(F_{H} = 0\), and check \(F_{V} \leq 0\);
the \emph{V}-only branch follows analogously. Both channels are off when \(G_{P} \leq
\min(\alpha_{H},\alpha_{V})\), while coexistence requires \(F_{H} = F_{V} = 0\). Define

\begin{equation}\label{sm:eq:5}
\mu = \frac{2G_{P}}{\alpha_{H} + \alpha_{V}},\qquad \delta = \frac{\alpha_{H} - \alpha_{V}}{\alpha_{H} + \alpha_{V}},\qquad d = \frac{1 - \eta}{1 + \eta}
\end{equation}

For coexistence, let \(T = x_{H} + x_{V}\) and \(Q = x_{H} - x_{V}\). The two gain-clamping
conditions give \(u_{1} + u_{2} = 2/\mu\) and \(\delta(1 + T) + d^{2}Q = 0\). The steady-state
inversion balance is

\begin{equation}\label{sm:eq:6}
R = \frac{N_{1} + N_{2}}{\tau} + \gamma_{H}n_{H} + \gamma_{V}n_{V}
\end{equation}

Substituting these relations into the balance gives Eq.~\eqref{eq:steady-state} of the main
text:

\begin{subequations}\label{sm:eq:7}
\begin{align}
(1 + \delta)x_{H} + (1 - \delta)x_{V} &= \mu - 1\label{sm:eq:7a}\\
x_{H} - x_{V} &= - \frac{\delta}{d^{2}}(1 + x_{H} + x_{V})\label{sm:eq:7b}
\end{align}
\end{subequations}

The port power is \(P_{p} = \hslash\omega\gamma_{p,out}n_{p}\), where \(\gamma_{p,out}\) is the
effective escape rate through the measured port, distinct from the total loss rate
\(\gamma_{p}\). Feedback changes both the total loss and steady-state inversion, so fixed
pumping does not require constant total port power.

For \(\mu > 1\), \(\eta < 1\), and positive losses, requiring both photon numbers to be positive
gives

\begin{equation}\label{sm:eq:8}
\lvert\delta\rvert < \delta_c,\qquad
\delta_c = \frac{\mu-\sqrt{\mu^2-4d^2(\mu-1)}}{2}
\end{equation}

Fig.~\ref{sm:fig:2}(a) compares the coexistence half-width for different coupling ratios
\(\eta\). Increasing \(\eta\) narrows the coexistence window. At fixed \(\mu=2\), the
intracavity photon-number contrast \(C_{n}\) changes across a smaller range of loss bias in
Fig.~\ref{sm:fig:2}(b). At \(\eta=1\), coexistence requires equal losses. Both \(\mu\) and
\(\delta\) vary along the experimental \emph{H}-feedback scan described in
Section~\ref{sm:sec:2.4}.

\par\addvspace{0.45em}
\noindent\begin{minipage}{\linewidth}
\centering
\includegraphics[width=5.42in,height=0.68\textheight,keepaspectratio]{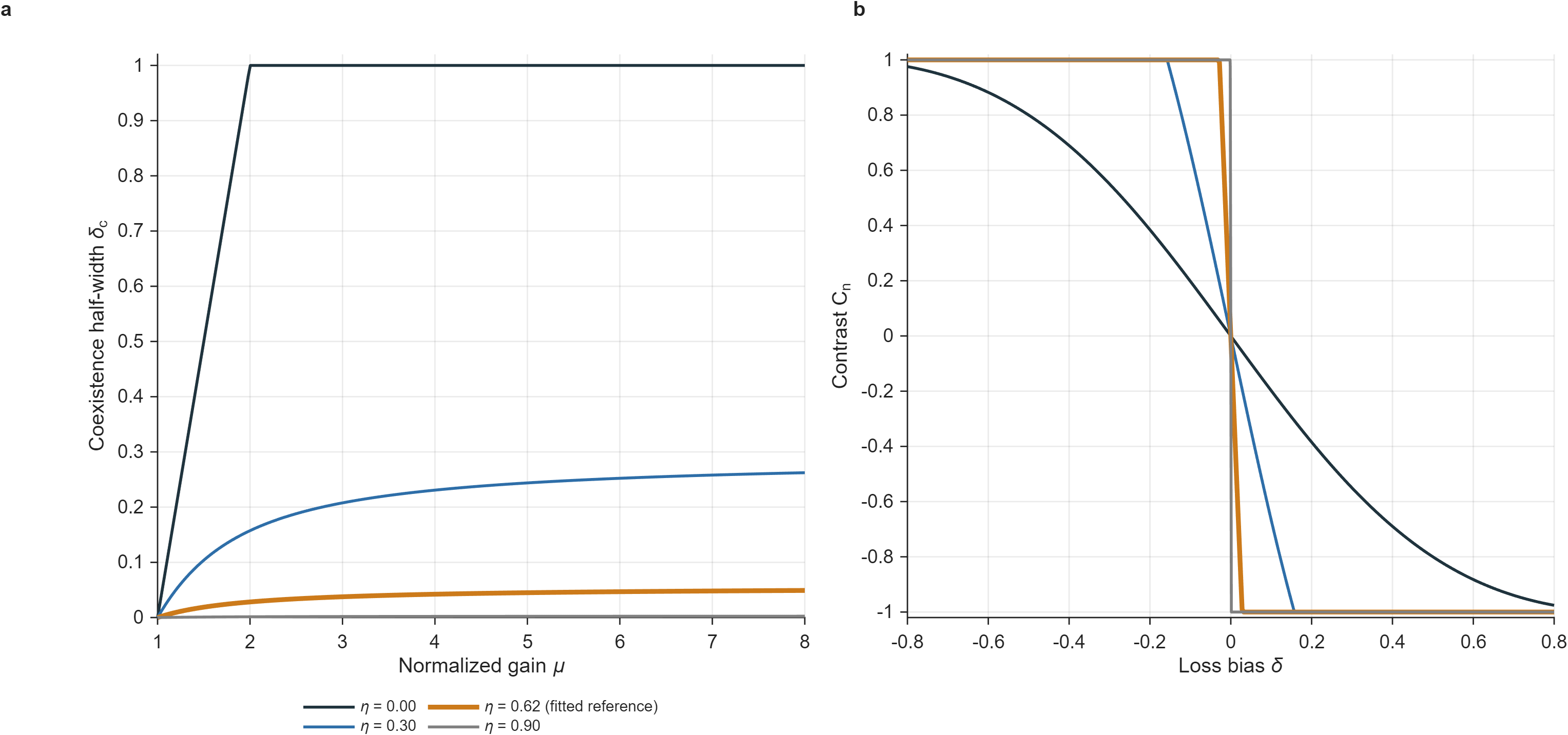}
\captionof{figure}{Calculated coexistence half-width and polarization transfer. (a) Coexistence half-width
\(\delta_c\) versus normalized gain \(\mu\) for different \(\eta\). (b) Intracavity
photon-number contrast \(C_{n}\) versus loss bias \(\delta\) at fixed \(\mu=2\). The orange
curves use \(\eta\approx0.618\) from the fit in Section~\ref{sm:sec:2.4}.}
\label{sm:fig:2}
\end{minipage}\par\addvspace{0.45em}

Setting \(x_{V} = 0\) and solving \(F_{H} = 0\) gives the \emph{H}-only steady state
\(x_{H}^{(H)}\). The net gain per round trip for a weak \emph{V} field is then

\begin{equation}\label{sm:eq:9}
F_{V|H} = \frac{G_{P}}{2}\sum_{j = 1}^{2}\frac{W_{V,j}}{1 + W_{H,j}{x_{H}}^{(H)}} - \alpha_{V}
\end{equation}

The condition \(F_{V|H} = 0\) defines the \emph{V} lasing boundary. For \(G_{P} > \alpha_{V}\)
and \(F_{V|H} < 0\), \emph{V} can lase without the control but is suppressed when \emph{H}
depletes the shared inversion, giving the effective switch-off region in Fig.~\ref{fig:model}(c)
of the main text. For \(G_{P} \leq \alpha_{V}\), the signal itself is below threshold.

\suppsubsection{sm:sec:2.3}{Cross-saturation and power response}

A first-order weak-saturation expansion of the inversion denominators in Eq.~\eqref{sm:eq:3},
with equal pumping and symmetric coupling, gives

\begin{equation}\label{sm:eq:10}
\frac{\beta_{\mathrm{cross}}}{\beta_{\mathrm{self}}}=\frac{2\eta}{1+\eta^2}
\end{equation}

At \(\eta \approx 0.618\), this ratio is approximately 0.894. The coupling-weight ratio \(\eta\)
is distinct from the cross-to-self-saturation coefficient ratio in the weak-saturation
expansion.

The differential intensity response of two polarization modes can characterize their coupling.
At fixed pump and \emph{V} loss, a change in \emph{H} feedback during coexistence satisfies
\(\eta du_{1} + du_{2} = 0\). Differentiating Eq.~\eqref{sm:eq:3} and converting to port power
using \(P_{p} = s_{p}x_{p}\) gives

\begin{equation}\label{sm:eq:11}
\frac{dP_{V}}{dP_{H}} = - \frac{s_{V}}{s_{H}}\frac{\eta({u_{1}}^{2} + {u_{2}}^{2})}{\eta^{2}{u_{1}}^{2} + {u_{2}}^{2}} < 0
\end{equation}

This expression gives the negative power response between neighboring steady states in the
coexistence region for \(0 < \eta < 1\). If the inversion ratio varies little, the powers change
approximately linearly in opposite directions. The seven fit-data points at \(\varphi_{H}/\pi =
0.45\)--0.75 give a regression slope of approximately \ensuremath{-}0.854; the same model gives
\ensuremath{-}0.800. Both are interval regression slopes, distinct from the differential slope
at a single operating point.

\suppsubsection{sm:sec:2.4}{Feedback calibration, parameter fitting, and data processing}

In the main text, \(\Delta\varphi\) is the actual phase difference between the checkerboard
levels, whereas \(\varphi_{H}\) and \(\varphi_{V}\) are programmed SLM commands. The calculation
uses measured zeroth-order power calibration rather than inserting the commands into an ideal
cosine relation. Normalizing the externally measured zeroth-order power \(P_{0}(\varphi)\) of a
\(2\times 2\) macropixel checkerboard gives the additional round-trip loss

\begin{equation}\label{sm:eq:12}
\Delta\alpha(\varphi) = - \ln \frac{P_{0}(\varphi)}{P_{0}(0)}
\end{equation}

At \(\varphi/\pi = 0\), 0.2, 0.4, 0.6, 0.8, 1.0, 1.2, 1.4, 1.6, and 1.9, the zeroth-order powers
are 143, 143, 142, 140, 138, 135, 132, 128, 123, and 118 mW, respectively. They are converted to
logarithmic losses before shape-preserving piecewise cubic Hermite interpolation (PCHIP). The
relative zeroth-order power measured outside the cavity approximates the relative feedback into
the original intracavity mode, with one effective SLM interaction per round trip.

The joint fit uses a local scan at 20 A with the \emph{V} command fixed at zero and
\(\varphi_{H}/\pi = 0.40\)--0.85 in steps of 0.05. The ten \emph{H} powers are 21, 19, 16, 12,
8, 4, 3, 2, 1, and 1 mW; the \emph{V} powers are 9, 9, 12, 16, 18, 22, 23, 24, 25, and 26 mW.
These data are treated separately from the wide-range scan in Fig.~\ref{fig:contrast}(a) of the
main text. The gain and loss mapping is

\begin{subequations}\label{sm:eq:13}
\begin{align}
\alpha_{H} &= \alpha_{H,0} + \Delta\alpha(\varphi_{H}),\qquad G_{P} = \alpha_{H,0} + k(I - I_{H})\label{sm:eq:13a}\\
\alpha_{V} &= \alpha_{H,0} + k(I_{V} - I_{H} + {\Delta I}_{V})\label{sm:eq:13b}
\end{align}
\end{subequations}

The fixed anchors are \(\alpha_{H,0} = 0.36496\), \(k = 0.0417\)
A\textsuperscript{\ensuremath{-}1}, \(I_{H} = 13.75\) A, and \(I_{V} = 14.25\) A, giving
\(G_{P}(20\ A) = 0.625585\). The value of \(\alpha_{H,0}\) comes from the adopted component-loss
budget, and \(k\) from an existing calibration of half-wave-plate loss and threshold shifts; the
nominal channel thresholds set the gain baseline. These anchors are not independently determined
by the ten power pairs. The equivalent \emph{V}-threshold correction \(\Delta I_{V}\) is shared
across the scan.

For each pair of \(\eta\) and \(\Delta I_{V}\), Eq.~\eqref{sm:eq:4} selects the nonnegative
steady state \(x_{p,k}\) at each setting. A single scale factor \(s_{p}\) converts each channel
to mW. All 20 readings enter the equally weighted sum of squared residuals:

\begin{subequations}\label{sm:eq:14}
\begin{align}
s_{p} &= \frac{\sum_{k = 1}^{10}{x_{p,k}{P_{p,k}}^{\mathrm{obs}}}}{\sum_{k=1}^{10}x_{p,k}^2},\qquad {P_{p,k}}^{\mathrm{model}} = s_{p}x_{p,k}\label{sm:eq:14a}\\
J &= \sum_{p = H,V}{\sum_{k = 1}^{10}{(s_{p}x_{p,k} - {P_{p,k}}^{\mathrm{obs}})}^{2}},\qquad \mathrm{RMSE} = \sqrt{\frac{J}{20}}\label{sm:eq:14b}
\end{align}
\end{subequations}

Searching and refining over \(0 \leq \eta \leq 0.999\) and \(- 1 \leq \Delta I_{V}/A \leq 1\)
gives \(\eta = 0.618025\), \(\Delta I_{V} = - 0.168038\) A, \(s_{H} = 45.9721\) mW, and \(s_{V}
= 39.8486\) mW, with a joint root-mean-square error (RMSE) of 0.8823 mW. The factor \(s_{p}\) is
the port power per unit \(x_{p}\); the final three residual \emph{H} readings of 2, 1, and 1 mW
remain included in the error. Here, \(\eta\) is an effective coupling ratio under the adopted
calibration and model, rather than the fraction of shared ions.

The fit gives \(\alpha_{V} = 0.378803\). At fixed pump and \emph{V} loss, the scan trajectory is

\begin{equation}\label{sm:eq:15}
\mu = \frac{G_{P}}{\alpha_{V}}(1 - \delta) \approx 1.65148(1 - \delta)
\end{equation}

The seven constraint pairs in Fig.~\ref{fig:model}(d) of the main text correspond to
\(\varphi_{H}/\pi = 0.40\)--0.70. Measured coordinates are obtained from \(x_{H} = P_{H}/s_{H}\)
and \(x_{V} = P_{V}/s_{V}\), using the same scales for all points and retaining their deviations
from the model intersections.

Figure~\ref{fig:contrast} of the main text uses the measured power contrast \(C_{P}\), whereas
\(C_{n}\) in Fig.~\ref{fig:model} is the intracavity photon-number contrast. The two contrasts
are related by

\begin{equation}\label{sm:eq:16}
C_{P} = \frac{P_{H} - P_{V}}{P_{H} + P_{V}},\qquad C_{n} = \frac{\frac{P_{H}}{s_{H}} - \frac{P_{V}}{s_{V}}}{\frac{P_{H}}{s_{H}} + \frac{P_{V}}{s_{V}}}
\end{equation}

The two-dimensional measurements form a \(6\times 5\) grid with \(\varphi_{H}/\pi = 0\)--1.0 and
\(\varphi_{V}/\pi = 0\)--0.8, both in steps of 0.2. Equal-power positions are found by linear
interpolation of \(P_{H} - P_{V}\) between adjacent points. Gradients of \(C_{P}\) are
calculated on the original grid using central differences at interior points and one-sided
differences at the boundaries. The median absolute derivative along \(\varphi_{H}/\pi\), divided
by the corresponding value along \(\varphi_{V}/\pi\), is 2.94, characterizing static sensitivity
on this grid.

\suppsubsection{sm:sec:2.5}{Spatial numerical implementation check}

\par\addvspace{0.45em}
\noindent\begin{minipage}{\linewidth}
\centering
\includegraphics[width=5.68in,height=0.68\textheight,keepaspectratio]{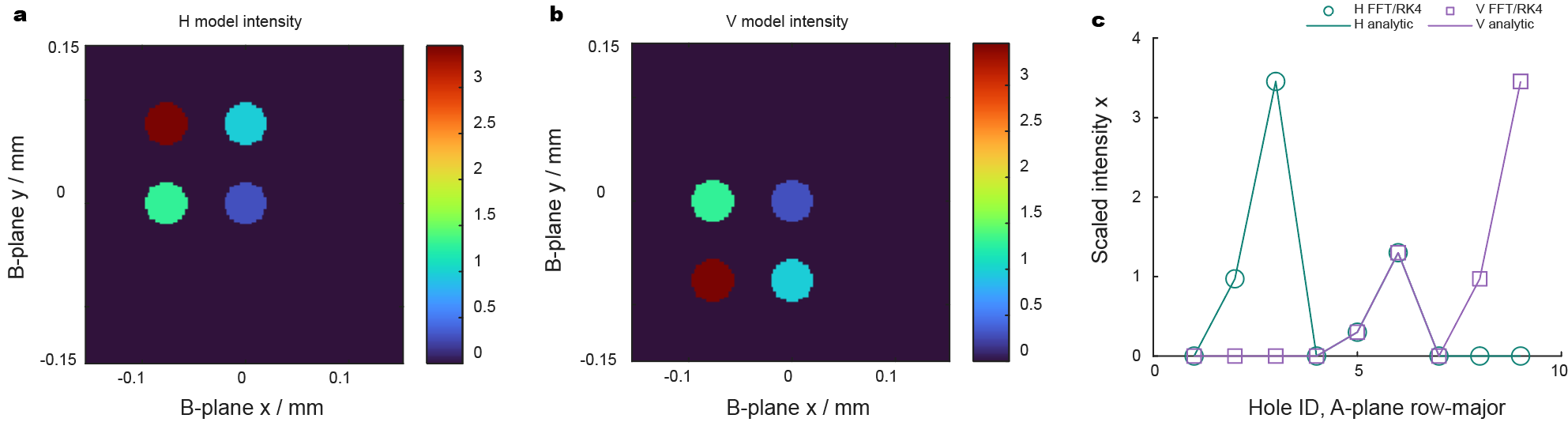}
\captionof{figure}{Numerical implementation check for a \(3\times 3\) aperture array at \(\eta = 0.618025\). (a,b)
Numerical \emph{H} and \emph{V} intensity distributions in plane B, respectively, shown on the
same color scale. (c) Comparison of normalized mean intensities for individual apertures with
the analytical steady states at the same parameters. Circles and squares denote numerical
\emph{H} and \emph{V} results, respectively; solid lines show the analytical values. Apertures
are numbered in row-major order in plane A.}
\label{sm:fig:3}
\end{minipage}\par\addvspace{0.45em}

Round-trip field propagation combined with gain evolution provides a numerical approach to
modeling laser arrays~[\hyperref[sm:bib:4]{4}]. Figure~\ref{sm:fig:3} shows spatial calculations
for a \(3\times 3\) aperture array with different normalized gains and loss biases assigned to
individual apertures. Plane A is the computational near-field plane containing the aperture
array, and plane B is its conjugate gain plane. Imaging from A to B introduces transverse
inversion and rescaling. Intensities are displayed in plane B, whereas aperture IDs retain the
row-major ordering in plane A to match the prescribed parameters of each aperture.
Fig.~\ref{sm:fig:3}(a) and Fig.~\ref{sm:fig:3}(b) show \emph{H} and \emph{V} intensities in
plane B, respectively, on the same color scale. Individual apertures exhibit \emph{H}-only,
\emph{V}-only, coexisting, or off states. Fig.~\ref{sm:fig:3}(c) compares the normalized mean
intensities for individual apertures. Circles and squares denote numerical \emph{H} and \emph{V}
results, respectively; solid lines show analytical steady-state values at the same parameters.
The two calculations agree in both the lasing state and intensity of each aperture.

The calculation assumes ideal self-imaging without additional inter-aperture coupling. This
comparison checks the spatial numerical implementation of the model and does not estimate
experimental inter-aperture crosstalk.

\suppsection{sm:sec:3}{Pattern control}

Figure~\ref{sm:fig:4} shows local suppression within a continuous pattern. The \emph{V} signal
emits in both the central and peripheral regions, while the smaller \emph{H} control spot mainly
covers the center. With the control applied, the central \emph{V} emission decreases and the
peripheral emission remains appreciable, producing an annular distribution with a central
depression. This local suppression is consistent with gain competition between the two
polarizations: \emph{H} lasing depletes the inversion in the overlap region and reduces the gain
available to \emph{V}. The weaker spatial overlap at the periphery leads to weaker suppression.

\emph{H}-only operation can produce a clear pattern, but during simultaneous lasing, residual
\emph{V} emission remains in the corresponding region and some light extends beyond the
perimeter. The control modifies \emph{V} lasing through gain competition, so the output need not
form an exact spatial complement of the control pattern. Field redistribution during
simultaneous lasing may affect the suppression profile, but its contribution requires further
verification.

\par\addvspace{0.45em}
\noindent\begin{minipage}{\linewidth}
\centering
\includegraphics[width=5.96in,height=0.68\textheight,keepaspectratio]{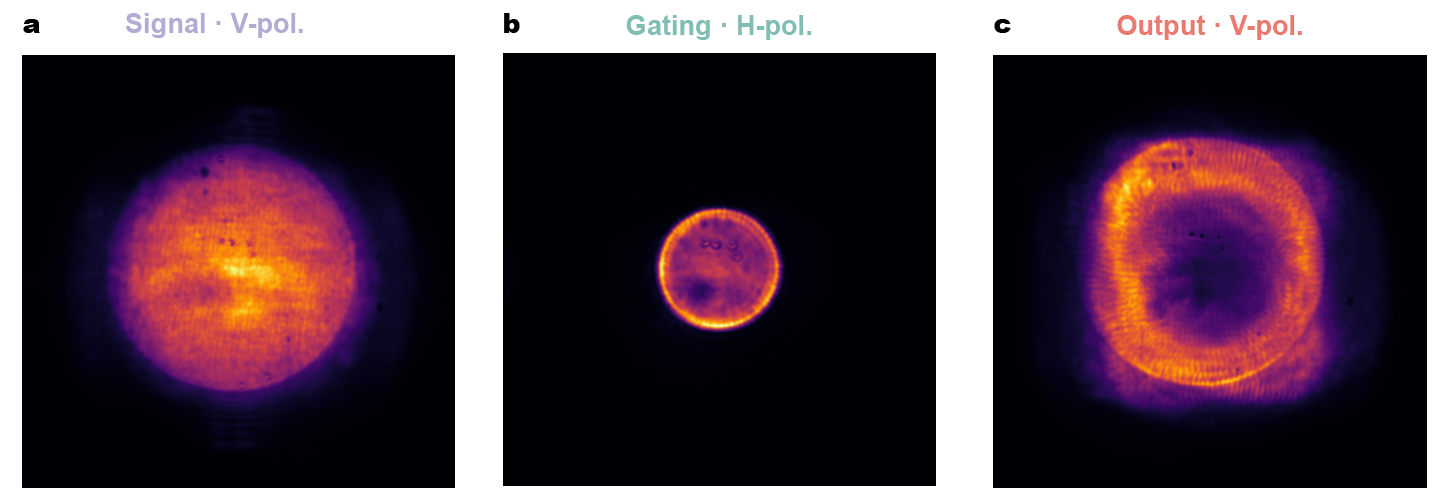}
\captionof{figure}{Pattern control of a continuous beam. (a) \emph{V} signal spot. (b) \emph{H} control spot,
mainly covering the signal center. (c) Measured \emph{V} output with \emph{H} control applied.}
\label{sm:fig:4}
\end{minipage}\par\addvspace{0.45em}

\suppsection{sm:sec:4}{\texorpdfstring{\emph{V} output patterns at different pump currents}{V output patterns at different pump currents}}

Figure~\ref{sm:fig:5} compares the \emph{V} output of a \(7\times 7\) array and a hexagonal
array at different pump currents. The feedback settings are fixed within each group as the pump
current increases from 17 to 22 A in 1 A steps. In Fig.~\ref{sm:fig:5}(a), all \emph{V} signal
sites in the \(7\times 7\) array are programmed on, while only four interior \emph{H} control
sites are on. In Fig.~\ref{sm:fig:5}(c), the peripheral sites become clearer as the current
increases, while the four controlled sites remain relatively dark.

In Fig.~\ref{sm:fig:5}(b), all \emph{V} signal sites in the hexagonal array are programmed on
and all \emph{H} control sites are off. Fig.~\ref{sm:fig:5}(d) shows weak or barely visible
emission at some sites at 17 A. As the current increases, more sites become clearly visible and
the hexagonal outline becomes more complete.

\par\addvspace{0.45em}
\noindent\begin{minipage}{\linewidth}
\centering
\includegraphics[width=6.15in,height=0.68\textheight,keepaspectratio]{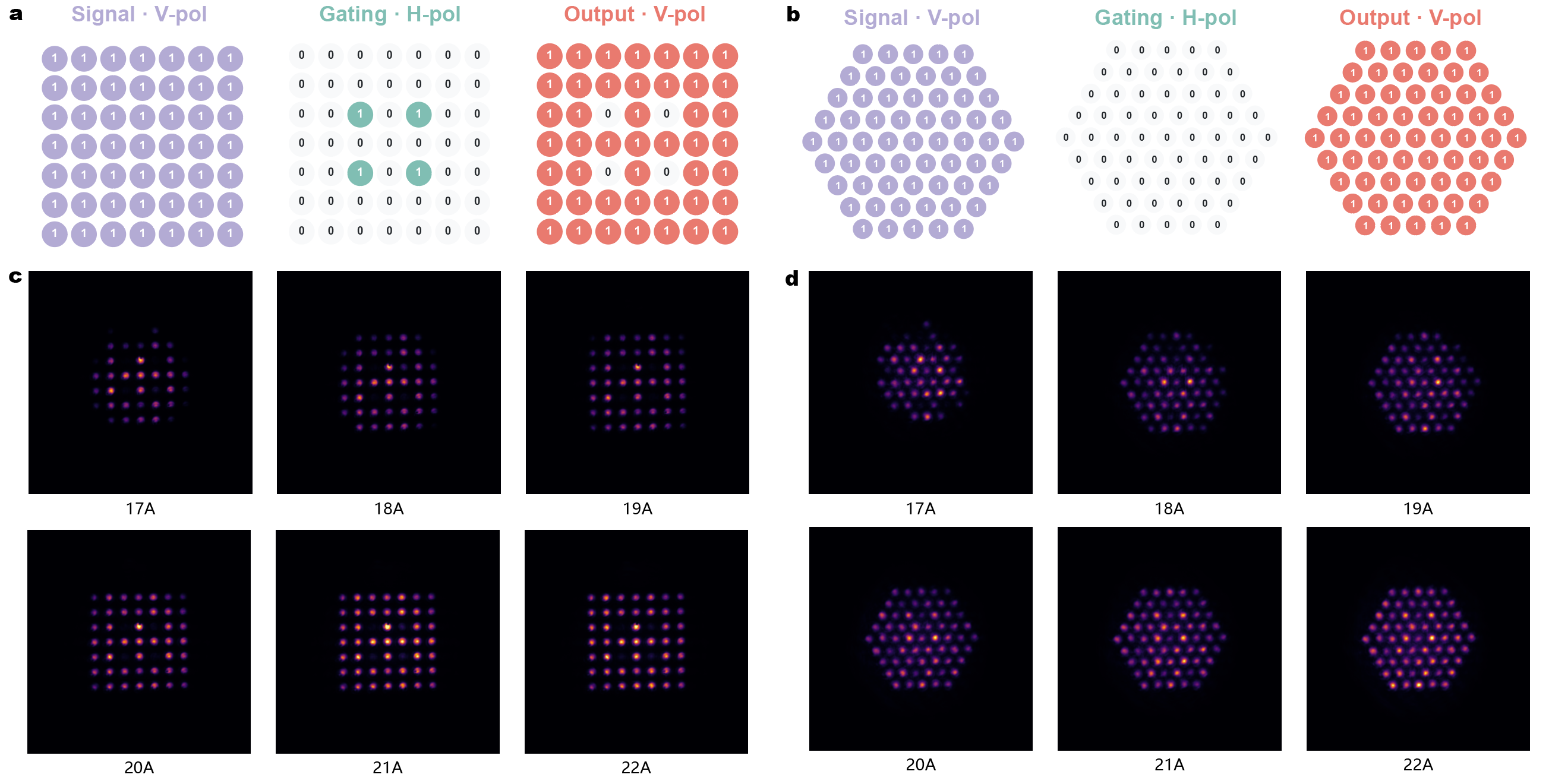}
\captionof{figure}{Effect of pump current on \emph{V} output patterns. (a,b) Settings for the \(7\times 7\) square
array and hexagonal array, respectively. Each group shows, from left to right, the \emph{V}
signal, \emph{H} control, and expected \emph{V} output schematics; 1 and 0 denote on and off
states. (c,d) Measured \emph{V} outputs at different pump currents for the two corresponding
settings.}
\label{sm:fig:5}
\end{minipage}\par\addvspace{0.45em}

\clearpage
\suppsection{sm:sec:5}{Temporal stability of the output pattern and power}

The output pattern and power are recorded over time with fixed signal and control feedback
settings. In Fig.~\ref{sm:fig:6}, all sites of an \(8\times 8\) \emph{V} signal array are
programmed on. \emph{H} control is off within a cross-shaped region and on at the remaining
sites, giving an expected cross-shaped \emph{V} output. Six images are acquired within 30 min.
The main cross-shaped structure and site arrangement remain stable over the 30 min recording
period.

\par\addvspace{0.45em}
\noindent\begin{minipage}{\linewidth}
\centering
\includegraphics[width=3.46in,height=0.68\textheight,keepaspectratio]{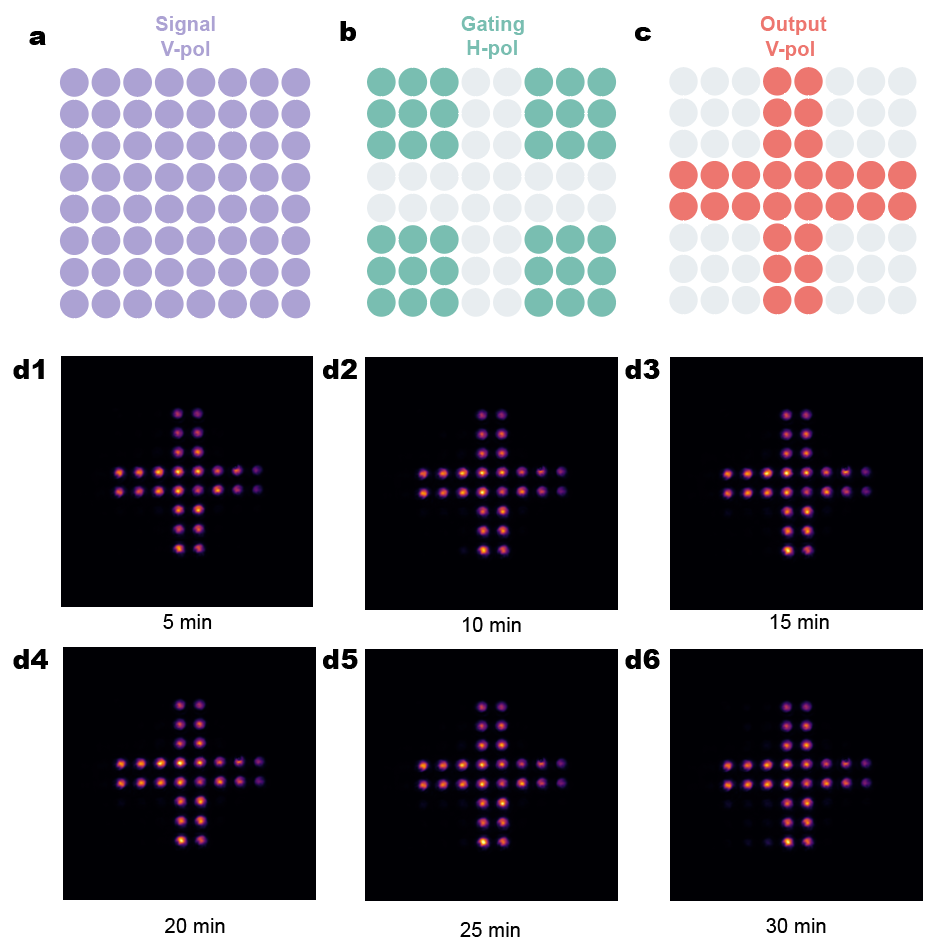}
\captionof{figure}{Temporal stability of the cross-shaped gating pattern. (a) \emph{V} signal array with all sites
programmed on. (b) \emph{H} control setting. (c) Expected \emph{V} output. (d1--d6) Six measured
\emph{V} output images acquired within 30 min at 5 min intervals.}
\label{sm:fig:6}
\end{minipage}\par\addvspace{0.45em}

Figure~\ref{sm:fig:7} reports power stability over 30 min, with readings taken at 1 min
intervals. The mean powers of the combined output, \emph{V} signal channel, and \emph{H} control
channel are 601.77, 241.97, and 355.63 mW, respectively, with relative root-mean-square (RMS)
fluctuations of 0.589\%, 0.671\%, and 0.986\%. All three relative RMS fluctuations are below
1\%, indicating good power stability of the combined output and both polarization channels over
the 30 min observation period.

\par\addvspace{0.45em}
\noindent\begin{minipage}{\linewidth}
\centering
\includegraphics[width=4.28in,height=0.68\textheight,keepaspectratio]{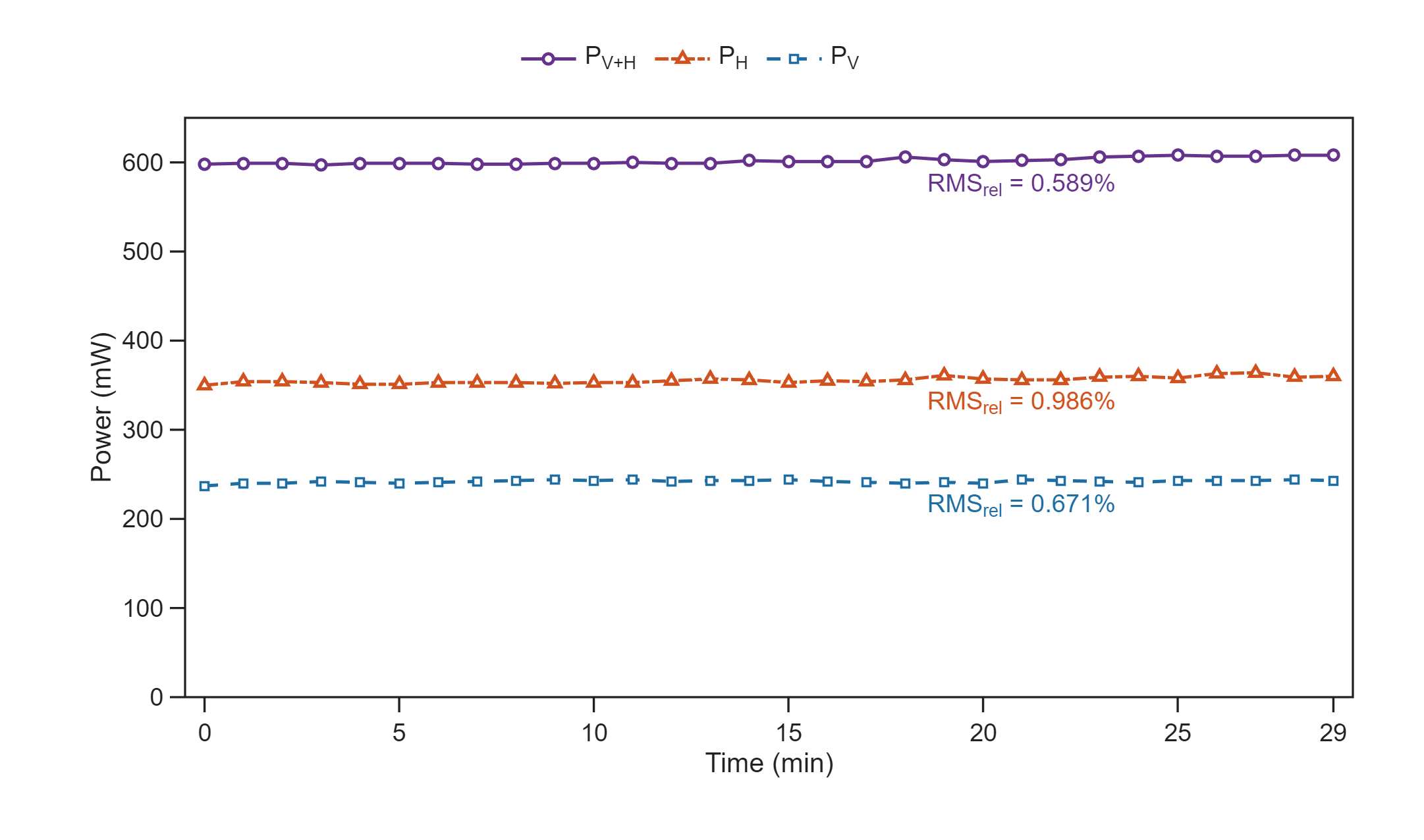}
\captionof{figure}{Temporal stability of the output power. The curves are independent measurements of the combined
output and the \emph{H} and \emph{V} channels, sampled every 1 min over 30 min for a total of 30
sets of readings. The relative RMS fluctuations are 0.589\%, 0.986\%, and 0.671\%, respectively.}
\label{sm:fig:7}
\end{minipage}\par\addvspace{0.45em}

\clearpage
\suppsection{sm:sec:6}{Effect of spatial misalignment on the gating pattern}

Fig.~\ref{sm:fig:8}(a) shows the programmed signal and control settings and the expected output.
The reference alignment defines the displacement origin, \(\Delta x = \Delta y = 0\).
Fig.~\ref{sm:fig:8}(b) shows the measured \emph{V} output at this reference: the four central
sites are strongly suppressed, while the surrounding array remains. Fig.~\ref{sm:fig:8}(c) and
Fig.~\ref{sm:fig:8}(d) show \emph{V} outputs for displacements along only \(x\) and only \(y\),
respectively. The central suppressed region remains discernible at \ensuremath{\pm}5 pixels; at
\ensuremath{\pm}25 pixels, residual emission increases at some central sites. In
Fig.~\ref{sm:fig:8}(e), the patterns are displaced equally along both \(x\) and \(y\). At
\ensuremath{\pm}25 pixels along both axes, residual emission also increases at the central
controlled sites, while the peripheral arrangement is largely retained. Relative displacement
changes the spatial overlap of the two fields, weakening competitive suppression at the intended
sites.

\par\addvspace{0.45em}
\noindent\begin{minipage}{\linewidth}
\centering
\includegraphics[width=5.93in,height=0.68\textheight,keepaspectratio]{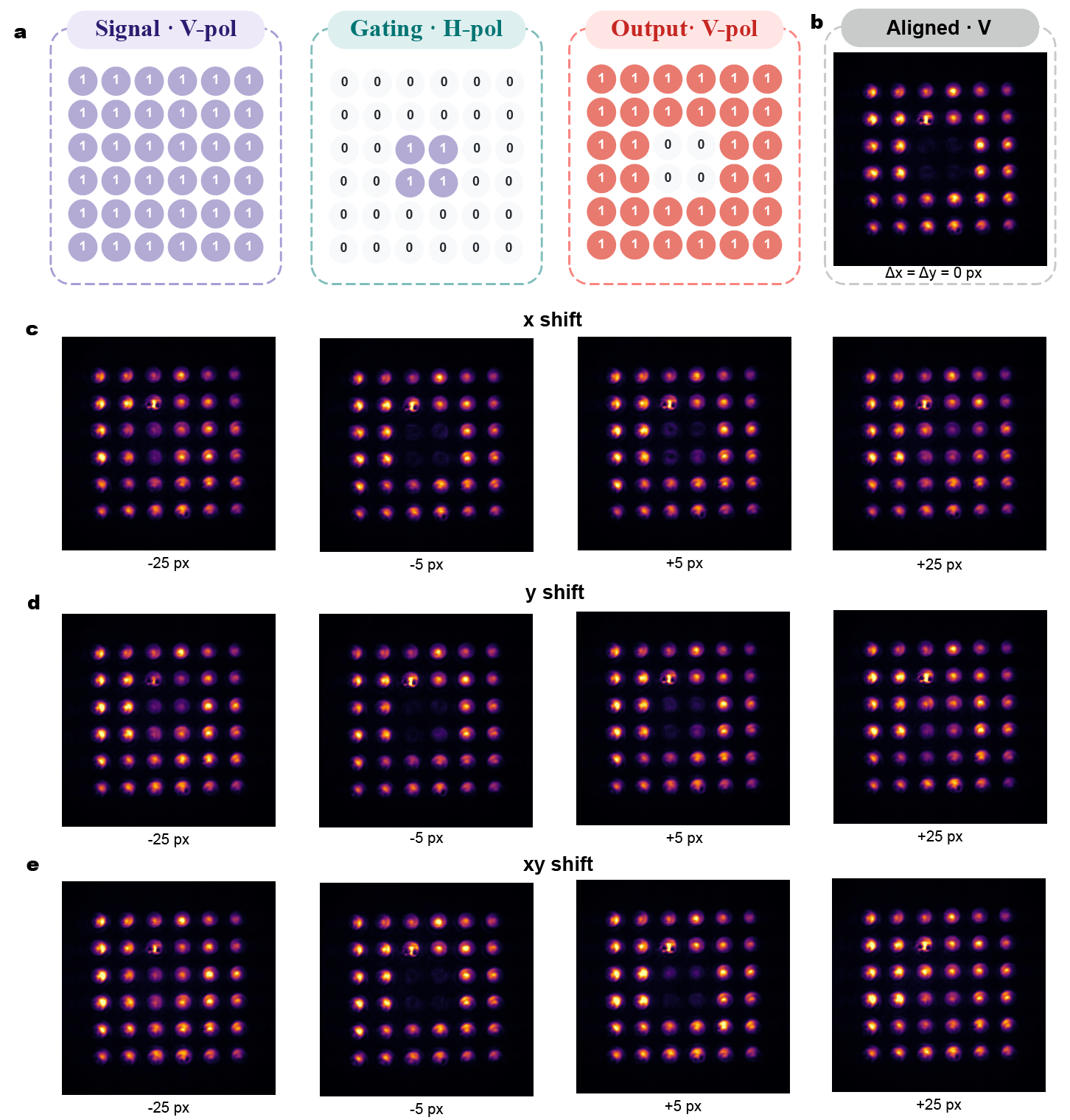}
\captionof{figure}{Effect of spatial misalignment on the gating pattern. (a) Schematics of the \emph{V} signal,
\emph{H} control, and expected \emph{V} output. (b) Measured \emph{V} output at the reference
alignment, \(\Delta x = \Delta y = 0\). (c) Displacement along \(x\) only, with \(\Delta y =
0\). (d) Displacement along \(y\) only, with \(\Delta x = 0\). (e) Equal displacements along
both \(x\) and \(y\). Panels (c--e) show measured \emph{V} outputs with displacement labels
\ensuremath{-}25, \ensuremath{-}5, +5, and +25 px from left to right in each group. Here, px
denotes a pixel in the SLM programming coordinates. In (e), \ensuremath{\pm}\(n\) px means
\((\Delta x,\Delta y) = ( \pm n, \pm n)\) px: both coordinates are displaced by \(n\) pixels in
the same positive or negative direction.}
\label{sm:fig:8}
\end{minipage}\par\addvspace{0.45em}

\clearpage
\suppsection{sm:sec:7}{Far-field patterns for different gating configurations}

Fig.~\ref{sm:fig:9}(a) shows the far-field measurement setup, with the output-coupler plane and
CCD sensor in the front and rear focal planes of the lens, respectively. Fig.~\ref{sm:fig:9}(b)
and Fig.~\ref{sm:fig:9}(d) show the two feedback settings; Fig.~\ref{sm:fig:9}(c) and
Fig.~\ref{sm:fig:9}(e) show the corresponding far fields. The far field reflects the angular
spectrum of the near field, with light from individual sites superposed in the rear focal plane
of the lens. In these measurements, the outputs form concentrated spots and do not reproduce the
near-field array site by site. The combined-polarization output is the intensity sum of the
orthogonal \emph{H} and \emph{V} components.

\par\addvspace{0.45em}
\noindent\begin{minipage}{\linewidth}
\centering
\includegraphics[width=6.94in,height=0.68\textheight,keepaspectratio]{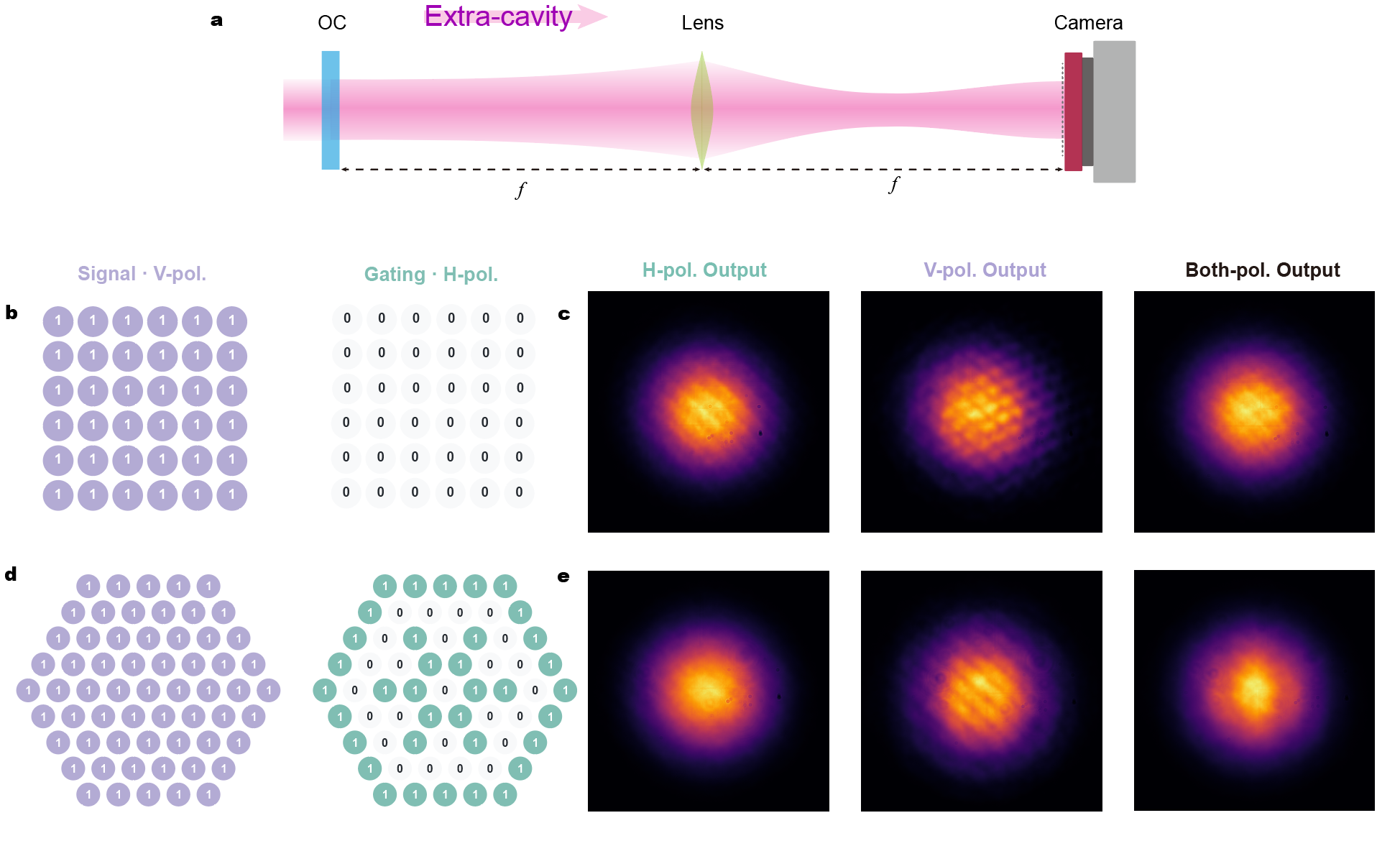}
\captionof{figure}{Far-field measurement setup and intensity distributions. (a) Measurement setup. OC, output
coupler; \emph{f}, lens focal length. (b,d) \emph{V} signal and \emph{H} control settings for
the \(6\times 6\) square array and hexagonal array, respectively. All \emph{V} sites are set to
1. All \emph{H} sites are set to 0 in the square array, while the perimeter and selected
interior \emph{H} sites are set to 1 in the hexagonal array. Here, 1 and 0 denote low- and
high-loss feedback settings, respectively. (c,e) Corresponding measured far fields, showing
\emph{H}, \emph{V}, and combined-polarization outputs from left to right in each group.}
\label{sm:fig:9}
\end{minipage}\par\addvspace{0.45em}

\section*{References}
\addcontentsline{stoc}{smreference}{References}
\begin{list}{[\arabic{enumiv}]}{%
  \usecounter{enumiv}
  \setlength{\leftmargin}{2.4em}
  \setlength{\labelwidth}{1.8em}
  \setlength{\labelsep}{0.6em}
  \setlength{\itemsep}{0pt}
  \setlength{\parsep}{0pt}}

\item\label{sm:bib:1} M. Nixon, B. Redding, A. A. Friesem, H. Cao, and N. Davidson, Efficient method for controlling the spatial coherence of a laser, Opt. Lett. \textbf{38}, 3858 (2013).

\item\label{sm:bib:2} S. Ngcobo, I. Litvin, L. Burger, and A. Forbes, A digital laser for on-demand laser modes, Nat. Commun. \textbf{4}, 2289 (2013).

\item\label{sm:bib:3} L. G. Wright, F. O. Wu, D. N. Christodoulides, and F. W. Wise, Physics of highly multimode nonlinear optical systems, Nat. Phys. \textbf{18}, 1018 (2022).

\item\label{sm:bib:4} M. Piccardo, M. de Oliveira, A. Toma, V. Aglieri, A. Forbes, and A. Ambrosio, Vortex laser arrays with topological charge control and self-healing of defects, Nat. Photonics \textbf{16}, 359 (2022).

\end{list}
\clearpage
\endgroup

\end{document}